\documentclass[11pt,a4paper]{article}

\usepackage[T1]{fontenc}
\usepackage{lmodern}
\usepackage{amsmath,amssymb,amsthm}
\usepackage[a4paper,margin=1in]{geometry}
\usepackage{microtype}
\usepackage{enumitem}
\usepackage{booktabs}
\usepackage[hidelinks]{hyperref}

\theoremstyle{plain}
\newtheorem{theorem}{Theorem}[section]
\newtheorem{lemma}[theorem]{Lemma}
\newtheorem{corollary}[theorem]{Corollary}
\newtheorem{conjecture}[theorem]{Conjecture}
\theoremstyle{definition}
\newtheorem{definition}[theorem]{Definition}
\newtheorem{example}[theorem]{Example}
\newtheorem{problem}{Problem}
\theoremstyle{remark}
\newtheorem{remark}[theorem]{Remark}

\newcommand{\Z}{\mathbb{Z}}

\newcommand{\D}{\mathrm{D}}
\newcommand{\lam}{\lambda}
\newcommand{\astar}{\alpha^{*}}
\newcommand{\lift}{\mathrm{lift}}
\newcommand{\team}[2]{[#1;#2]}

\setlist{itemsep=2pt,topsep=4pt}

\title{Finite Horizons in Pinwheel Covering:\\ How Long Can a Failing Team Keep Going?}
\author{Aarav Jalan\\[2pt]
\small Independent Researcher, Ahmedabad, India\\
\small \texttt{aaravjalan.chess@gmail.com}}
\date{}

\begin{document}
\maketitle

\begin{abstract}
\noindent A task must be done in every time slot, forever, by a team of agents. Each agent has a period $p$ and may work at most once in any $p$ consecutive slots. This is pinwheel covering. Kawamura and Kobayashi, and independently Mishra, proved that the team always succeeds when its density, the sum of the reciprocals of the periods, is at least 1.264..., and that no smaller constant works. We ask how long a team that is bound to fail can keep going. A failing team of density 1.264... minus $\varepsilon$ still covers more than $2/\varepsilon - 2$ consecutive slots, which is tight up to one slot. Likewise, every team with density above $1/2 + 1/3 + 1/5 + \dots + 1/(2^{k-1}+1)$ covers $2^k$ consecutive slots, which is best possible. Hence the optimal density theorem is equivalent to a sequence of finite statements, and covering a window gives a finite version of pinwheel covering whose thresholds rise to 1.264..., as Kanellopoulos proposed. The proofs rest on two short tools: an exact compression identity and a doubling principle. Finally, we compare with the theorem of Crittenden and Vanden Eynden that $k$ arithmetic progressions covering $2^k$ consecutive integers cover all integers. The analogue holds for at most three agents and for evenly spaced schedules, but a five-agent example suggests it fails in general.
\end{abstract}



\section{Introduction}

\subsection{Motivation}

A hospital ward needs one doctor on duty every night, and Dr.~$i$ may take at most one night in any $a_i$ consecutive nights. Can the rota run forever? This is a question of \emph{pinwheel covering}, also known as discretized point patrolling \cite{KS20,KKK25,KK26,Mis26}. There are $k$ agents. Agent $i$ has a positive integer \emph{period} $a_i$ and may work at most once in any $a_i$ consecutive time slots, and every slot must be covered by some agent. Pinwheel covering is the counterpart of the classical pinwheel problem of Holte et al.~\cite{HMRTV89}, in which each agent must instead work \emph{at least} once in every $a_i$ consecutive slots. Deciding whether a schedule exists is NP-hard \cite{KM26}, so simple conditions that guarantee a schedule are valuable.

\subsection{Background}

Agent $i$ can do at most a fraction $1/a_i$ of the work, so the \emph{density} $1/a_1+\dots+1/a_k$ must be at least $1$ for a schedule to exist. This is not enough. Agents of periods $2$, $3$ and $5$ have density $31/30$, yet they cannot cover even eight consecutive slots \cite{KK26}. The right threshold was conjectured by Kawamura and Soejima \cite{KS20} and proved recently by Kawamura and Kobayashi \cite{KK26} and, independently, by Mishra \cite{Mis26}: every instance whose density is at least
\begin{equation}\label{eq:alpha}
\astar=\frac12+\frac13+\frac15+\frac19+\frac1{17}+\cdots=\sum_{j\ge0}\frac{1}{2^j+1}\approx1.2645
\end{equation}
has a schedule. The constant cannot be lowered. The \emph{ruler instance} $F_k$, with periods $2,3,5,\dots,2^{k-1}+1$, cannot cover $2^k$ consecutive slots \cite[Theorem~17]{KS20}, and its density tends to $\astar$.

Finite versions of pinwheel problems have recently attracted attention \cite{KPKMP26,Kan26}. Kanellopoulos \cite{Kan26} studied a covering problem in which every agent is used a fixed number of times. He showed that it has no nontrivial density threshold, and he proposed, as future work, to find a finite covering problem whose thresholds respect the constant $\astar$.

\subsection{The question}

An instance without a schedule always fails after finitely many slots (Lemma~\ref{lem:certificate}), but the density theorem says nothing about \emph{when}. We call the largest number of consecutive slots that an instance can cover its \emph{lifetime}, and we ask three questions.
\begin{enumerate}[label=(Q\arabic*),leftmargin=3.2em]
\item How does the lifetime of a failing instance depend on its density?
\item Which density guarantees that $N$ consecutive slots can be covered?
\item How long can a failing instance with $k$ agents last?
\end{enumerate}
Question (Q3) has a famous relative. Erdős conjectured, and Crittenden and Vanden Eynden proved \cite{CV69,CV70}, that \emph{any $k$ arithmetic progressions that cover $2^k$ consecutive integers cover all integers}. Balister, Bollobás, Morris, Sahasrabudhe and Tiba later gave a short proof \cite{BBMST20}. The extremal example, in which the $j$-th progression consists of the numbers that leave remainder $2^j$ on division by $2^{j+1}$, is exactly how the ruler instance spends its longest run (Corollary~\ref{cor:ruler}). So it is natural to ask whether $k$ agents that can cover $2^k$ consecutive slots can always cover forever.

\subsection{Contributions}

Our contributions are as follows. Precise statements are given in Section~\ref{sec:results}.
\begin{itemize}[leftmargin=1.5em]
\item \textbf{Two exact tools.} A \emph{compression identity} computes the lifetime exactly whenever a team of $a-1$ agents of period $a$ is present. A \emph{doubling principle} limits how much one extra agent can extend a lifetime. Each gives a one-line proof of a known family of bad instances.
\item \textbf{A stability form of the density theorem.} Failing instances with density close to $\astar$ must last a long time. A failing instance of density $\astar-\varepsilon$ covers more than $2/\varepsilon-2$ consecutive slots, and this is tight up to one slot.
\item \textbf{Sharp thresholds for windows.} Every instance whose density exceeds that of $F_k$ covers $2^k$ consecutive slots, and $F_k$ itself shows that this is best possible. Hence the density theorem is equivalent to a sequence of finite statements, and covering a window is a finite covering problem of the kind proposed in \cite{Kan26}.
\item \textbf{The critical horizon.} Let $f(k)$ be the shortest window that certifies a schedule for every instance with $k$ agents. We show that $f(k)$ is finite, that $2^k\le f(k)\le f(k-1)^k$ and $f(k+1)\ge2f(k)$, and that $f(k)=2^k$ for $k\le3$. As a consequence, we find the exact density threshold for one, two and three agents.
\item \textbf{Arithmetic covers.} If every agent works at evenly spaced times, then a cover of $2^k$ consecutive slots guarantees a schedule, exactly as in the Erdős problem. A five-agent example with an irregular run of $34$ slots suggests that the general answer is different.
\end{itemize}
The proofs are elementary. The only result from the literature that we use is the density theorem, and only in Sections~\ref{sec:stability} and~\ref{sec:horizon}.

\subsection{Proof ideas}

\emph{Compression.} When $a-1$ agents of period $a$ are present, they can take every slot except one in each block of $a$, and they can never do better. The other agents then see a calendar in which only one slot in $a$ counts, so a period $c$ behaves like $c/a$, rounded up. Making both directions precise gives an exact formula.

\emph{Doubling.} Suppose an instance cannot cover $L$ consecutive slots, and we add one agent of period $L+1$. The new agent must step in at least once in every $L$ consecutive slots, but it can work only once in any $L+1$ consecutive slots. This rules out windows of length $2L$.

\emph{Stability.} Start from a failing instance with lifetime $\lam$, and put $L=\lam+1$. Add agents of periods $L+1$, $2L+1$, $4L+1$, and so on. By doubling, each new agent at most doubles the lifetime, so the enlarged instance still fails. By the density theorem, its density stays below $\astar$. Adding up the densities of the new agents gives the stability inequality, and all our density results follow from it.

\emph{Critical horizon.} If a failing instance with $k$ agents lasts very long, its agent with the longest period must keep stepping in between runs of the other $k-1$ agents, so its period is bounded. A pigeonhole argument on the finitely many ``rest states'' of the agents then bounds the lifetime.

\emph{Organization.} Section~\ref{sec:prelim} gives the definitions and collects all notation in Table~\ref{tab:notation}. Section~\ref{sec:results} states the main results, Sections~\ref{sec:tools} to~\ref{sec:arith} prove them, and Section~\ref{sec:open} discusses open problems.

\section{Definitions and notation}\label{sec:prelim}

\begin{definition}[Instances, covers and schedules]
An \emph{instance} is a finite list $A=(a_1,\dots,a_k)$ of positive integers, the \emph{periods} of its agents. Agents with the same period are still different agents, and the order of the list does not matter. A \emph{window} is a set of $N$ consecutive integers, called \emph{slots}. A \emph{cover} of a window by $A$ assigns one agent to each slot, so that any two slots assigned to the same agent $i$ are at least $a_i$ apart. A \emph{schedule} is a cover of all of $\Z$, and $A$ is \emph{schedulable} if it has one. The \emph{lifetime} $\lam(A)$ is the largest $N$ such that $A$ covers a window of $N$ slots, or $\infty$ if there is no largest such $N$.
\end{definition}

Shifting a cover gives another cover, so it does not matter which window of length $N$ we use, and we simply say that $A$ \emph{covers $N$ consecutive slots}. The empty instance has lifetime $0$. All notation is collected in Table~\ref{tab:notation}. We use the convention $a\cdot\infty+b=\infty$.

\begin{table}[!ht]
\centering
\small
\renewcommand{\arraystretch}{1.18}
\begin{tabular}{@{}p{0.2\textwidth}p{0.74\textwidth}@{}}
\toprule
\textbf{Symbol} & \textbf{Meaning}\\
\midrule
$\Z$ & the integers\\
$k!$ & the factorial $1\cdot2\cdots k$\\
$\lceil x\rceil$, $\lfloor x\rfloor$ & $x$ rounded up, and rounded down, to an integer\\
$A$, $B$, $C$ & instances, that is, lists of periods\\
$|A|$ & the number of agents of $A$\\
$\D(A)$ & the density of $A$, the sum of $1/p$ over all periods $p$ of $A$\\
$\team{a}{x}$ & a \emph{team} of $x$ agents, all of period $a$\\
$A+B$ & the instance consisting of all agents of $A$ and all agents of $B$\\
$A+b$, \ $A-b$ & $A$ with one agent of period $b$ added, or removed\\
$\lceil C/a\rceil$ & $C$ with every period $c$ replaced by $\lceil c/a\rceil$\\
$\lift_a(B)$ & $B$ with every period $b$ replaced by $ab-a+1$\\
$\lam(A)$ & the lifetime of $A$: the largest number of consecutive slots that $A$ can cover\\
$F_k$ & the ruler instance with periods $2^0+1,2^1+1,\dots,2^{k-1}+1$, that is $2,3,5,9,\dots$; $F_0$ is empty\\
$S_k$ & the density of $F_k$, that is $\sum_{j=0}^{k-1}1/(2^j+1)$\\
$\astar$ & the optimal density constant $\sum_{j\ge0}1/(2^j+1)\approx1.2645$, the limit of $S_k$\\
$\Phi(L)$ & the series $\sum_{j\ge0}1/(2^jL+1)$, for $L\ge1$\\
$\Delta(N)$ & the largest density of an instance that cannot cover $N$ consecutive slots\\
$g(k)$ & the largest finite lifetime of an unschedulable instance with $k$ agents\\
$f(k)$ & the critical horizon $g(k)+1$\\
$\theta(k)$ & the largest density of an unschedulable instance with $k$ agents\\
\bottomrule
\end{tabular}
\caption{Notation used throughout the paper.}
\label{tab:notation}
\end{table}

The series $\Phi$ is decreasing, $\Phi(1)=\astar$, and since $\Phi(2^k)=\sum_{j\ge k}1/(2^j+1)$ is the tail of the series for $\astar$,
\begin{equation}\label{eq:phi2k}
\astar-\Phi(2^k)=S_k\qquad\text{for every }k\ge0.
\end{equation}

\begin{lemma}[Basic facts]\label{lem:basic}
Let $A$ be an instance.
\begin{enumerate}[label=(\alph*)]
\item Adding agents or decreasing periods never decreases the lifetime, and it keeps a schedulable instance schedulable.
\item In any $N$ consecutive slots, an agent of period $p$ works at most $\lceil N/p\rceil$ times.
\item If $A$ has an agent of period $1$, or a team $\team{a}{x}$ with $x\ge a$, then $A$ is schedulable.
\end{enumerate}
\end{lemma}

\begin{proof}
(a) The old cover is still a cover. (b) The slots used by the agent are pairwise at least $p$ apart. (c) An agent of period $1$ can take every slot. In a team with $x\ge a$, let the $j$-th agent take the slots that leave remainder $j$ on division by $a$, for $j=1,\dots,a$.
\end{proof}

The next lemma is standard; compare \cite[Claim~16]{KL25}. We include a short proof because we use its periodic form.

\begin{lemma}[Finite certificates]\label{lem:certificate}
Let $A$ be a nonempty instance with periods $a_1,\dots,a_k$, and let $P=a_1a_2\cdots a_k$. If $A$ covers $P$ consecutive slots, then $A$ has a periodic schedule. Consequently, $A$ is schedulable if and only if $\lam(A)=\infty$, and $\lam(A)\le P-1$ if $A$ is not schedulable.
\end{lemma}

\begin{proof}
Fix a cover of the slots $1,\dots,P$. For $0\le t\le P$, let $r_i(t)$ be the number of further slots that agent $i$ must rest after slot $t$. That is, $r_i(t)=a_i-1-(t-u)$ if agent $i$ last worked in a slot $u>t-a_i$, and $r_i(t)=0$ otherwise. The \emph{rest vector} $r(t)=(r_1(t),\dots,r_k(t))$ has two properties. Agent $i$ may work in slot $t+1$ exactly when $r_i(t)=0$. And $r(t+1)$ depends only on $r(t)$ and on the agent chosen for slot $t+1$: that agent's entry becomes $a_i-1$, and every other positive entry drops by one.

Since $r_i(t)$ takes only $a_i$ values, the rest vector takes at most $P$ values, so $r(s)=r(s')$ for some $0\le s<s'\le P$. Let $w$ be the sequence of agents used in the slots $s+1,\dots,s'$. After slot $s$ we may repeat $w$ forever: each copy starts from the rest vector $r(s)$, so by the two properties it is allowed, and it ends at $r(s)$ again. This gives a cover of the slots $1,2,3,\dots$ that is periodic after slot $s$, with period $Q=s'-s$. Extending the periodic part to all of $\Z$ gives a periodic schedule, because any two uses of an agent can be shifted by the same multiple of $Q$ into the slots after $s$, where they are far enough apart. The remaining claims follow, since a schedule contains a cover of every window.
\end{proof}

We use one result from the literature.

\begin{theorem}[Optimal density theorem \cite{KK26,Mis26}]\label{thm:opt}
Every instance $A$ with $\D(A)\ge\astar$ is schedulable.
\end{theorem}

\section{Main results}\label{sec:results}

\subsection{Two tools}

\begin{theorem}[Compression identity]\label{thm:compression}
Let $a\ge2$ and let $C$ be any instance. Then
\[
\lam\big(\team{a}{a-1}+C\big)=a\cdot\lam\big(\lceil C/a\rceil\big)+a-1 .
\]
In particular, $\team{a}{a-1}+C$ is schedulable if and only if $\lceil C/a\rceil$ is schedulable.
\end{theorem}

\begin{theorem}[Doubling principle]\label{thm:doubling}
Let $B$ be an instance that cannot cover $L$ consecutive slots, where $L\ge1$, and let $z\ge1$. Then $B+\team{zL+1}{z}$ cannot cover $(z+1)L$ consecutive slots. In particular, it is not schedulable.
\end{theorem}

\subsection{Stability of the density theorem}

\begin{theorem}[Stability theorem]\label{thm:stability}
Every unschedulable instance $A$ satisfies
\[
\D(A)+\Phi\big(\lam(A)+1\big)\le\astar .
\]
\end{theorem}

Since $\Phi$ is positive, Theorem~\ref{thm:stability} strengthens Theorem~\ref{thm:opt}. It has the following consequences.

\begin{corollary}\label{cor:main}
\leavevmode
\begin{enumerate}[label=(\alph*)]
\item \textbf{Windows.} For every $N\ge1$, every instance of density greater than $\astar-\Phi(N)$ covers $N$ consecutive slots. That is, $\Delta(N)\le\astar-\Phi(N)$.
\item \textbf{Powers of two.} For every $k\ge1$, every instance of density greater than $S_k$ covers $2^k$ consecutive slots, and $F_k$ does not. That is, $\Delta(2^k)=S_k$. In particular, $\Delta(N)$ increases to $\astar$ as $N\to\infty$.
\item \textbf{A finite form of the density theorem.} Theorem~\ref{thm:opt} is equivalent to the statement in (b) holding for every $k$.
\item \textbf{Survival time.} Every unschedulable instance satisfies
\[
\lam(A)>\frac{2}{\astar-\D(A)}-2 .
\]
For the ruler instances this is tight up to one slot: $\lam(F_k)<2/(\astar-S_k)-1$.
\end{enumerate}
\end{corollary}

\subsection{The critical horizon}

\begin{theorem}[Critical horizon]\label{thm:horizon}
For every $k\ge1$, the number $g(k)$ is finite. So $f(k)=g(k)+1$ is the shortest window length with the following property: every instance with $k$ agents that covers $f(k)$ consecutive slots is schedulable. Moreover:
\begin{enumerate}[label=(\roman*)]
\item $f(1)=2$, and $f(k)\le f(k-1)^k$ for $k\ge2$; in particular, $f(k)\le 2^{k!}$;
\item $f(k)\ge 2^k$;
\item $f(k+a-1)\ge a\cdot f(k)$ for every $a\ge2$; in particular, $f(k+1)\ge2f(k)$;
\item $f(2)=4$ and $f(3)=8$.
\end{enumerate}
\end{theorem}

\begin{corollary}[Density thresholds for few agents]\label{cor:theta}
For every $k\ge1$,
\[
S_k\le\theta(k)\le\astar-\Phi\big(f(k)\big)<\astar ,
\]
and $\theta(k)=S_k$ whenever $f(k)=2^k$. In particular, $\theta(1)=\tfrac12$, $\theta(2)=\tfrac56$ and $\theta(3)=\tfrac{31}{30}$. So an instance with at most three agents and density greater than $S_k$ is schedulable, and $F_k$ shows that this is sharp.
\end{corollary}

\subsection{Arithmetic covers}

We call a cover \emph{arithmetic} if, for every agent, the slots in which it works form an arithmetic progression. A set of at most two slots always counts as one.

\begin{theorem}[Arithmetic covers]\label{thm:arith}
If $k$ agents have an arithmetic cover of $2^k$ consecutive slots, then they have a periodic schedule. The number $2^k$ cannot be replaced by $2^k-1$.
\end{theorem}

\begin{conjecture}\label{conj:34567}
The instance $(3,4,5,6,7)$ is not schedulable.
\end{conjecture}

In Section~\ref{sec:arith} we show that $(3,4,5,6,7)$ covers $34$ consecutive slots. So Conjecture~\ref{conj:34567} would give $f(5)\ge35>2^5$, and then $f(k)\ge35\cdot2^{k-5}$ for all $k\ge5$ by Theorem~\ref{thm:horizon}(iii). The analogue of the Erdős problem would then fail from five agents on, although it holds for arithmetic covers and for at most three agents.

\section{Proofs of the two tools}\label{sec:tools}

\begin{proof}[Proof of Theorem~\ref{thm:compression}]
Write $A=\team{a}{a-1}+C$ and $B=\lceil C/a\rceil$, and match each agent of $C$ with the agent of $B$ that it becomes.

\emph{Spreading out a cover of $B$.} Suppose that $B$ covers the slots $1,\dots,m$. We cover the slots $1,\dots,am+a-1$ by $A$ as follows. Slot $as$ goes to the agent that $B$ uses in slot $s$. Every other slot $t$ goes to the $j$-th agent of the team, where $j$ is the remainder of $t$ on division by $a$. Team agents then work exactly every $a$ slots. If an agent of period $c$ is used by $B$ in slots $s<s'$, then $s'-s\ge\lceil c/a\rceil$, so its two uses in the new cover are $a(s'-s)\ge c$ apart. Hence $\lam(A)\ge am+a-1$ for every $m\le\lam(B)$.

\emph{Squeezing a cover of $A$.} Suppose that $A$ covers the slots $1,\dots,N$. The team has $a-1$ agents, and each works at most once in any $a$ consecutive slots. So every block of $a$ consecutive slots contains a slot used by an agent of $C$. List these slots as $t_1<t_2<\dots<t_n$. The $\lfloor N/a\rfloor$ disjoint blocks $\{1,\dots,a\}$, $\{a+1,\dots,2a\}$, \dots\ show that $n\ge\lfloor N/a\rfloor$, and consecutive slots in the list are at most $a$ apart. Now give slot $r$ of a new window to the agent used in slot $t_r$. If an agent of period $c$ is used in $t_r$ and $t_{r'}$ with $r<r'$, then $c\le t_{r'}-t_r\le a(r'-r)$, so $r'-r\ge\lceil c/a\rceil$. This is a cover of $n$ consecutive slots by $B$, so $\lam(B)\ge\lfloor N/a\rfloor$ for every $N\le\lam(A)$. Hence $\lam(A)\le a\lam(B)+a-1$.

Both arguments also apply when a lifetime is infinite. The last claim then follows from Lemma~\ref{lem:certificate}.
\end{proof}

\begin{corollary}[Ruler instances]\label{cor:ruler}
For every $k\ge1$, $\lam(F_k)=2^k-1$. A longest cover is the \emph{ruler cover}. It gives slot $t$ to the agent of period $2^j+1$, where $2^j$ is the largest power of $2$ dividing $t$. In this cover, that agent works exactly in the slots that leave remainder $2^j$ on division by $2^{j+1}$.
\end{corollary}

\begin{proof}
Removing the agent of period $2$ from $F_k$ leaves the periods $2^j+1$ with $1\le j<k$, and $\lceil(2^j+1)/2\rceil=2^{j-1}+1$. So Theorem~\ref{thm:compression} with $a=2$ gives $\lam(F_k)=2\lam(F_{k-1})+1$. As $\lam(F_0)=0$, we get $\lam(F_k)=2^k-1$. In the ruler cover, consecutive uses of the agent of period $2^j+1$ are $2^{j+1}$ apart, and every $t<2^k$ has $j<k$.
\end{proof}

\begin{proof}[Proof of Theorem~\ref{thm:doubling}]
Suppose that $B+\team{zL+1}{z}$ covers the window $W=\{1,\dots,(z+1)L\}$. Call the $z$ added agents \emph{long}, and let $x_1<x_2<\cdots$ be the slots that they cover. The other slots are covered by $B$, so they contain no run of $L$ consecutive slots. Hence each of the $z+1$ disjoint blocks $\{jL+1,\dots,(j+1)L\}$, $0\le j\le z$, contains some $x_r$, and consecutive $x_r$ are at most $L$ apart. So the $z+1$ slots $x_1,\dots,x_{z+1}$ all lie within $zL+1$ consecutive slots. But in $zL+1$ consecutive slots each long agent works at most once, and there are only $z$ long agents. This is a contradiction.
\end{proof}

\begin{corollary}[Known families, revisited]\label{cor:known}
\textup{(a)} \textup{\cite[Lemma~4.1]{Jal26}} If $B$ cannot cover $L$ consecutive slots, then $B+\team{zL+1}{z}$ is unschedulable. \textup{(b)} \textup{\cite[Theorem~4.1]{Jal26}} For $a\ge2$, the instance $\team{a}{a-1}+(a+1)$ cannot cover $2a$ consecutive slots. \textup{(c)} \textup{\cite[Theorem~17]{KS20}} The ruler instance $F_k$ cannot cover $2^k$ consecutive slots.
\end{corollary}

\begin{proof}
Part (a) is Theorem~\ref{thm:doubling}. For (b), the team cannot cover $a$ consecutive slots by Lemma~\ref{lem:basic}(b); apply Theorem~\ref{thm:doubling} with $L=a$ and $z=1$. For (c), note that $F_k=F_{k-1}+(2^{k-1}+1)$ and use induction with $L=2^{k-1}$ and $z=1$.
\end{proof}

\begin{remark}
The doubling principle can be attained. By Theorem~\ref{thm:compression}, $\team{a}{a-1}+\team{za+1}{z}$ has lifetime exactly $(z+1)a-1$, because $z$ agents of period $z+1$ cover exactly $z$ consecutive slots.
\end{remark}

\section{Proof of the stability theorem}\label{sec:stability}

\begin{proof}[Proof of Theorem~\ref{thm:stability}]
By Lemma~\ref{lem:certificate}, $\lam(A)$ is finite. Put $L=\lam(A)+1$, let $A_0=A$, and let $A_{m+1}=A_m+(2^mL+1)$ for $m\ge0$. We claim that $A_m$ cannot cover $2^mL$ consecutive slots. This holds for $m=0$ by the choice of $L$, and the step from $m$ to $m+1$ is Theorem~\ref{thm:doubling} with horizon $2^mL$ and $z=1$. So no $A_m$ is schedulable, and Theorem~\ref{thm:opt} gives
\[
\D(A_m)=\D(A)+\sum_{j=0}^{m-1}\frac{1}{2^jL+1}<\astar\qquad\text{for every }m\ge0 .
\]
Letting $m\to\infty$ proves the theorem.
\end{proof}

\begin{proof}[Proof of Corollary~\ref{cor:main}]
(a) If $A$ does not cover $N$ consecutive slots, then $A$ is unschedulable and $\lam(A)+1\le N$. As $\Phi$ is decreasing, Theorem~\ref{thm:stability} gives $\D(A)\le\astar-\Phi(\lam(A)+1)\le\astar-\Phi(N)$.

The maximum $\Delta(N)$ exists. An instance with at least $N$ agents covers $N$ slots, and replacing every period larger than $N$ by $N$ raises the density without changing whether $N$ consecutive slots can be covered, because such an agent works at most once in the window anyway. So only finitely many instances need to be compared.

(b) By \eqref{eq:phi2k} and (a), every instance of density greater than $S_k$ covers $2^k$ consecutive slots. The instance $F_k$ has density $S_k$ and lifetime $2^k-1$ by Corollary~\ref{cor:ruler}. So $\Delta(2^k)=S_k$. Since $\Delta$ never decreases, is at most $\astar$ by (a), and $S_k\to\astar$, we get $\Delta(N)\to\astar$.

(c) Theorem~\ref{thm:opt} implies (b), as shown above. Conversely, assume (b) for every $k$. If $\D(A)\ge\astar$, then $\D(A)>S_k$ for every $k$, so $A$ covers $2^k$ consecutive slots for every $k$. Then $\lam(A)=\infty$, and $A$ is schedulable by Lemma~\ref{lem:certificate}.

(d) Put $L=\lam(A)+1$. For $j\ge1$ we have $2^jL+1<2^j(L+1)$, so
\[
\Phi(L)>\sum_{j\ge0}\frac{1}{2^j(L+1)}=\frac{2}{L+1}.
\]
By Theorem~\ref{thm:stability}, $\astar-\D(A)\ge\Phi(L)>2/(L+1)$, which rearranges to the claim. For $F_k$, \eqref{eq:phi2k} gives $\astar-S_k=\Phi(2^k)<\sum_{j\ge0}2^{-j-k}=2^{1-k}$. Hence $2/(\astar-S_k)-1>2^k-1=\lam(F_k)$.
\end{proof}

\begin{remark}
The bound in Corollary~\ref{cor:main}(a) is not attained for every $N$. An instance fails to cover three slots exactly when it is a single agent of period at least $2$ or two agents of periods at least $3$. Two agents of periods $2\le q$ cover three slots by the pattern $2,q,2$, and three agents can each work once. So $\Delta(3)=2/3$. On the other hand, $\Phi(3)<\tfrac14+\tfrac17+\tfrac1{13}+\tfrac1{12}<0.554$ and $\astar>S_6>1.233$, so $\astar-\Phi(3)>0.679>2/3$.
\end{remark}

\section{The critical horizon}\label{sec:horizon}

The key step bounds the periods of a failing instance that lasts a long time.

\begin{lemma}[Long periods]\label{lem:longperiod}
Let $k\ge2$, suppose that $g(k-1)$ is finite, and let $A$ be an unschedulable instance with $k$ agents and $\lam(A)\ge 2g(k-1)+2$. Then every period of $A$ is at most $g(k-1)+1$.
\end{lemma}

\begin{proof}
Let $p$ be the largest period of $A$, and let $A'=A-p$. If $A'$ were schedulable, so would be $A$; hence $\lam(A')\le g(k-1)$. Take a cover of $\lam(A)$ consecutive slots. The slots not used by the agent of period $p$ form runs covered by $A'$, each of length at most $g(k-1)$. If that agent worked at most once, the window would have length at most $2g(k-1)+1$. So it works at least twice, and two consecutive uses are at most $g(k-1)+1$ apart. Since they are also at least $p$ apart, $p\le g(k-1)+1$.
\end{proof}

Lemma~\ref{lem:longperiod} is in the spirit of the period bounds of Kobayashi and Lin \cite[Claim~17]{KL25}, which they used to obtain fixed-parameter algorithms.

\begin{proof}[Proof of Theorem~\ref{thm:horizon}]
(i) An agent of period $1$ is schedulable, and one agent of period at least $2$ covers exactly one slot. So $g(1)=1$ and $f(1)=2$. Now let $k\ge2$, assume that $g(k-1)$ is finite, and let $A$ be unschedulable with $k$ agents. If $\lam(A)\ge 2g(k-1)+2$, then all periods are at most $f(k-1)$ by Lemma~\ref{lem:longperiod}, so $\lam(A)\le f(k-1)^k-1$ by Lemma~\ref{lem:certificate}. Otherwise $\lam(A)\le2f(k-1)-1$, which is also at most $f(k-1)^k-1$, as $f(k-1)\ge2$ and $k\ge2$. So $g(k)\le f(k-1)^k-1$, and by induction every $g(k)$ is finite and $f(k)\le 2^{k!}$.

(ii) By Corollary~\ref{cor:ruler}, $F_k$ is unschedulable and has lifetime $2^k-1$.

(iii) Since $g(k)$ is finite, it is attained by some unschedulable instance $B$ with $k$ agents. As $\lceil(ab-a+1)/a\rceil=b$, Theorem~\ref{thm:compression} with $C=\lift_a(B)$ shows that $\team{a}{a-1}+\lift_a(B)$ is unschedulable, has $k+a-1$ agents and has lifetime $a\,g(k)+a-1$. Hence $g(k+a-1)+1\ge a\,(g(k)+1)$.

(iv) By (ii), it suffices to show that $g(2)\le3$ and $g(3)\le7$. Let $A$ be unschedulable with smallest period $p$; then $p\ge2$ by Lemma~\ref{lem:basic}(c).

\emph{Two agents, periods $p\le q$.} If $p=2$, then $q\ge3$, since two agents of period $2$ are schedulable. Theorem~\ref{thm:compression} with $a=2$ gives $\lam(A)=2\lam(\lceil q/2\rceil)+1=3$, because a single agent of period $\lceil q/2\rceil\ge2$ has lifetime $1$. If $p\ge3$, then by Lemma~\ref{lem:basic}(b) the two agents cover at most two of any three consecutive slots. So $g(2)\le3$.

\emph{Three agents, periods $p\le q\le r$.} If $p=2$, Theorem~\ref{thm:compression} gives $\lam(A)=2\lam(B)+1$ for the two-agent instance $B=(\lceil q/2\rceil,\lceil r/2\rceil)$. As $\lam(A)$ is finite, $B$ is unschedulable, so $\lam(B)\le3$ and $\lam(A)\le7$. If $p=q=3$, then $r\ge4$, since three agents of period $3$ are schedulable, and Theorem~\ref{thm:compression} with $a=3$ gives $\lam(A)=3\cdot1+2=5$. If $p=3<q$, then in any $8$ consecutive slots the agents work at most $3+2+2=7$ times by Lemma~\ref{lem:basic}(b). If $p\ge4$, they work at most $2+2+2=6$ times. So $g(3)\le7$.
\end{proof}

\begin{proof}[Proof of Corollary~\ref{cor:theta}]
The ruler instance gives $\theta(k)\ge S_k$. If $A$ is unschedulable with $k$ agents, then $\lam(A)+1\le f(k)$. Since $\Phi$ is decreasing, Theorem~\ref{thm:stability} gives $\D(A)\le\astar-\Phi(f(k))$. When $f(k)=2^k$, this equals $S_k$ by \eqref{eq:phi2k}. The values for $k\le3$ follow from Theorem~\ref{thm:horizon}(iv).
\end{proof}

\begin{remark}
Since $k$ agents have at most $k$ distinct periods, $\theta(k)$ is at most the threshold for $k$ distinct periods in \cite{Jal26}. For two and three agents it is lower: $5/6$ instead of $1$, and $31/30$ instead of $13/12$.
\end{remark}

\section{Arithmetic covers and a five-agent example}\label{sec:arith}

\begin{proof}[Proof of Theorem~\ref{thm:arith}]
Fix an arithmetic cover of a window $W$ of $2^k$ slots. For each agent $i$ that works in $W$, choose a residue class $R_i$ that contains its slots. If agent $i$ works at least twice, let $R_i$ be the class of its slots modulo their common difference $d_i$. If it works once, in slot $t$, let $R_i$ be the class of $t$ modulo $d_i=a_i$. In both cases $d_i\ge a_i$. The classes $R_i$ are at most $k$ arithmetic progressions, and they cover $2^k$ consecutive integers. By the theorem of Crittenden and Vanden Eynden \cite{CV69,CV70,BBMST20}, they cover all of $\Z$.

Now give each slot $t\in\Z$ to the agent $i$ with the smallest index such that $t\in R_i$. Each agent $i$ then works only in slots of $R_i$, which are pairwise at least $d_i\ge a_i$ apart. So this is a schedule, and it is periodic, with period the least common multiple of the $d_i$.

For sharpness, the ruler cover of $F_k$ in Corollary~\ref{cor:ruler} is arithmetic and covers $2^k-1$ consecutive slots, but $F_k$ is not schedulable.
\end{proof}

So the Erdős bound holds exactly for arithmetic covers, with the same extremal configuration as for covering systems. An instance with $f(k)>2^k$ must therefore rely on irregular covers. The following example shows that such covers exist.

\begin{example}\label{ex:34}
The five agents of periods $3,4,5,6,7$ have density $459/420\approx1.093$, and they cover $34$ consecutive slots by the sequence
\[
3\,4\,5\,3\,6\,7\,3\,4\,5\,3\,6\,4\,3\,7\,5\,3\,4\,6\,3\,5\,7\,3\,4\,6\,3\,5\,4\,3\,7\,6\,3\,4\,5\,3 ,
\]
in which each number names the period of the agent used. The table lists the slots used by each agent, numbering the slots from $1$ to $34$. Every gap is at least the period, so the sequence is a cover.

\begin{center}
\small
\begin{tabular}{@{}lll@{}}
\toprule
Period & Slots used & Gaps\\
\midrule
3 & $1,4,7,\dots,31,34$ & all equal to $3$\\
4 & $2,8,12,17,23,27,32$ & $6,4,5,6,4,5$\\
5 & $3,9,15,20,26,33$ & $6,6,5,6,7$\\
6 & $5,11,18,24,30$ & $6,7,6,6$\\
7 & $6,14,21,29$ & $8,7,8$\\
\bottomrule
\end{tabular}
\end{center}
The agents of periods $4$, $5$, $6$ and $7$ do not work at evenly spaced times.
\end{example}

The tools of Section~\ref{sec:tools} do not settle Conjecture~\ref{conj:34567}. For each agent of period $p$, the other four agents can cover $p$ consecutive slots. For $p\le4$ they each work once, and for $p=5,6,7$ they use the sequences $3\,4\,6\,3\,7$, \ $3\,4\,5\,3\,7\,4$ and $3\,4\,5\,3\,6\,4\,3$. So no agent is forced to step in within every window of its own length, and Theorem~\ref{thm:doubling} and Lemma~\ref{lem:longperiod} do not apply.

\section{Discussion and open problems}\label{sec:open}

The stability theorem turns a single threshold into a quantitative statement: the closer a failing instance is to $\astar$, the longer it must survive. One limitation is that Theorem~\ref{thm:stability} and its corollaries inherit their dependence on Theorem~\ref{thm:opt}, whose known proofs \cite{KK26,Mis26} rely on computer verification. Sections~\ref{sec:tools} and~\ref{sec:arith} and Theorem~\ref{thm:horizon} do not use it.

Exhaustive computer searches, not used in any proof, support Conjecture~\ref{conj:34567}. They indicate that $(3,4,5,6,7)$ covers $34$ consecutive slots but no more, and that $f(4)=16$, $f(5)=35$ and $f(6)=103$. Proofs that can be checked by hand would be welcome.

\begin{problem}
Determine $\Delta(N)$ for every $N$. Is the bound $\Delta(N)\le\astar-\Phi(N)$ attained only when $N$ is a power of two?
\end{problem}

\begin{problem}
Prove Conjecture~\ref{conj:34567}, and determine the growth of $f(k)$. Is $f(k)/2^k$ bounded?
\end{problem}

\begin{problem}
Is $\theta(k)=S_k$ for every $k$? That is, is the ruler instance the densest unschedulable instance with $k$ agents? By Corollary~\ref{cor:theta}, this holds whenever $f(k)=2^k$.
\end{problem}

\begin{problem}
Develop the same theory for pinwheel packing, where the optimal threshold is $5/6$ \cite{Kaw26}. Is there an exact compression identity, and a stability form of Kawamura's theorem?
\end{problem}

\section*{Declarations}

\noindent\textbf{Funding.} This research received no external funding.

\noindent\textbf{Conflict of interest.} The author declares no conflict of interest.

\noindent\textbf{Use of generative AI.} During the preparation of this manuscript, the authors used Anthropic's Claude to assist with improving linguistic clarity, refining the organization of the manuscript, and enhancing the readability of certain passages. All mathematical formulations, research contributions, analytical reasoning, proofs, results, and interpretations were developed and critically evaluated by the authors. All AI-assisted suggestions were independently reviewed and verified, and the authors take full responsibility for the accuracy, originality, and integrity of the published work.

\end{document}